\documentclass[conference, 9pt]{IEEEtran}
\IEEEoverridecommandlockouts
\usepackage{hhline}
\usepackage{colortbl}
\usepackage{centernot}
\usepackage{pbox}
\usepackage{amsmath}
\usepackage{amsfonts}
\usepackage{url}
\usepackage{bm}
\usepackage{comment}
\usepackage{graphicx}
\usepackage[hidelinks]{hyperref}
\usepackage{epstopdf}
\usepackage{multirow}
\usepackage{color}
\usepackage{tabu}
\usepackage{mdframed}
\usepackage{syntax}
\usepackage{fancyvrb}
\usepackage{subfig}
\usepackage{cleveref}
\crefname{figure}{fig.}{figures}
\Crefname{figure}{Fig.}{Figures}
\Crefname{table}{TABLE}{Tables}
\usepackage[ruled,linesnumbered,algo2e]{algorithm2e}
\usepackage[noend]{algpseudocode}
\usepackage{algorithmicx}
\usepackage{algpseudocode}
\usepackage{paralist}
\usepackage{stmaryrd}
\usepackage{tikz}
\usepackage[referable]{threeparttablex}
\usepackage{tabularx}
\usepackage{booktabs}
\usepackage{array}
\usepackage{fancyhdr}
\usepackage{float}
\usepackage{xspace}
\usepackage{pifont}
\usepackage{balance}
\usepackage{xcolor}% http://ctan.org/pkg/xcolor
\usepackage{cite}
\usepackage{tablefootnote}
\usepackage[normalem]{ulem}
\usepackage{amssymb}
\usetikzlibrary{arrows.meta,positioning,fit,backgrounds,calc,shapes.geometric}

\newcommand{\sys}{{LeanHardware}\xspace}
\newcommand{\lrtl}{\texttt{LeanRTL}\xspace}
\newcommand{\leanspec}{\texttt{LeanSpec}\xspace}

\newcommand{\refines}{\sqsubseteq}

\tikzset{
  lsbox/.style={rectangle, rounded corners=2pt, draw=black!70, thin,
                align=center, inner sep=2.4pt, font=\scriptsize},
  lsspec/.style={lsbox, fill=blue!10, draw=blue!60},
  lsimpl/.style={lsbox, fill=green!12, draw=green!50!black},
  lsproof/.style={lsbox, fill=violet!12, draw=violet!70},
  lsgap/.style={lsbox, fill=red!10, draw=red!70, font=\scriptsize\bfseries},
  lsplain/.style={lsbox, fill=black!4},
  lsar/.style={-{Latex[length=1.6mm]}, thin, draw=black!75},
  lsarr/.style={-{Latex[length=1.6mm]}, thin, draw=red!70, densely dashed},
  lslab/.style={font=\tiny, inner sep=1pt},
}

\usepackage{tikz}
\usepackage{xcolor}

\usepackage{graphicx}
\usepackage{adjustbox}

\usepackage{float}

\newfloat{figtab}{htb}{fgtb}
\makeatletter
  \newcommand\figcaption{\def\@captype{figure}\caption}
  \newcommand\tabcaption{\def\@captype{table}\caption}
\makeatother

\definecolor{princetonorange}{RGB}{255,143,0}

\definecolor{lightgreen}{RGB}{198, 224, 183}
\definecolor{lightred}{RGB}{240, 205, 176}
\definecolor{leansilicon}{HTML}{CDE09A}
\begin{document}

\title{\sys: Bringing Formal Assurance to Vibe Hardware Development from Intent to RTL via Lean 4}

\author{
    \IEEEauthorblockN{
        Wenji Fang$^{1\dagger}$,
        Ziyi Yang$^{2\dagger}$,
        Peichen Xie$^{3\ddagger}$,
        Xian Zhang$^3$,
        Ruize Tang$^3$,
        Tianyu Chen$^3$,
        Fan Yang$^3$, \\
        Jing Wang$^1$,
        Yao Lu$^1$,
        Mengming Li$^1$,
        Wenkai Li$^1$,
        Zhiyuan Yan$^2$,
        Hongce Zhang$^{1,2}$,
        Zhiyao Xie$^{1*}$
    }
    \IEEEauthorblockA{$^1$Hong Kong University of Science and Technology}
    \IEEEauthorblockA{$^2$Hong Kong University of Science and Technology (Guangzhou)} \IEEEauthorblockA{$^3$Microsoft Research}
    % \IEEEauthorblockA{
    %     $\dagger$Equal contribution.\\
    %     $*$Corresponding author.\\
    %     $\S$This work was conducted during Wenji Fang's internship at Microsoft Research Asia.
    %     \vspace{-5pt}
    % }
}

\maketitle

\begin{abstract}
As LLMs become increasingly capable of generating RTL,
ensuring that AI-generated hardware faithfully implements
designer intent remains a fundamental challenge.
This requires addressing two correctness gaps:
natural-language specifications may not accurately capture
intended behavior, and generated RTL may not satisfy
the resulting specifications.
To address these challenges, we present \sys, a formal-methods-based
framework that brings end-to-end assurance to vibe hardware
development from designer intent to RTL in two stages.
In Stage~1, \sys uses executable \leanspec models
to identify specification uncertainties through concrete execution
and clarify intended behavior through designer feedback.
In Stage~2, \sys directly generates Verilog,
translates it into \lrtl using a deterministic parser,
and constructs Lean-checked refinement proofs
against the clarified \leanspec reference models.
Across 329 designs from four benchmarks, \sys achieves
98\%, 98\%, 94\%, and 91\% functional correctness
on VerilogEval, RTLLM, CVDP, and ChipBench, respectively.
With the same backbone LLM, Stage~1 improves RTL correctness
from 81.5\% to 96.0\% on corrected benchmarks,
while Stage~2 establishes unbounded refinement proofs
for 79.0\% and 92.1\% of designs against cycle-level
and transaction-level specifications, respectively.
Our results show that proof-guided correction further
improves weaker LLMs, while for stronger LLMs,
specification clarification drives most correctness gains
and formal proving primarily provides certification.
\end{abstract}

\maketitle

\begingroup
\renewcommand{\thefootnote}{\fnsymbol{footnote}}
\footnotetext[2]{Equal contribution.}
\footnotetext[3]{Project leader \& industry contact (peichenxie@microsoft.com).}
\footnotetext[1]{Corresponding author (eezhiyao@ust.hk).}
% \footnotetext[7]{Work done during Wenji Fang's internship at Microsoft Research Asia.}
\endgroup

\begingroup
\renewcommand{\thefootnote}{}
\footnotetext{Work done during Wenji Fang's internship at Microsoft Research.}
\footnotetext{This work focuses on functional RTL that does not target specific semiconductor design, manufacturing, or packaging.}
\endgroup

\section{Introduction}

\textbf{AI is changing how hardware is developed.}
Recent advances in LLM capabilities have made AI-driven hardware development increasingly
practical~\cite{pinckney2025revisiting,fang2025cfm,zang2025dawn}. In this emerging \emph{vibe hardware development} paradigm, designers
express high-level functional intent through natural-language
specifications, while LLM-based AI agents handle RTL implementation details.
However, AI-generated RTL can still contain functional errors,
making it challenging to ensure that the implementation
faithfully reflects the designer's intent.\looseness=-1

\begin{figure}[!t]
  \centering
  \vspace{-.05in}
  \includegraphics[width=\linewidth]{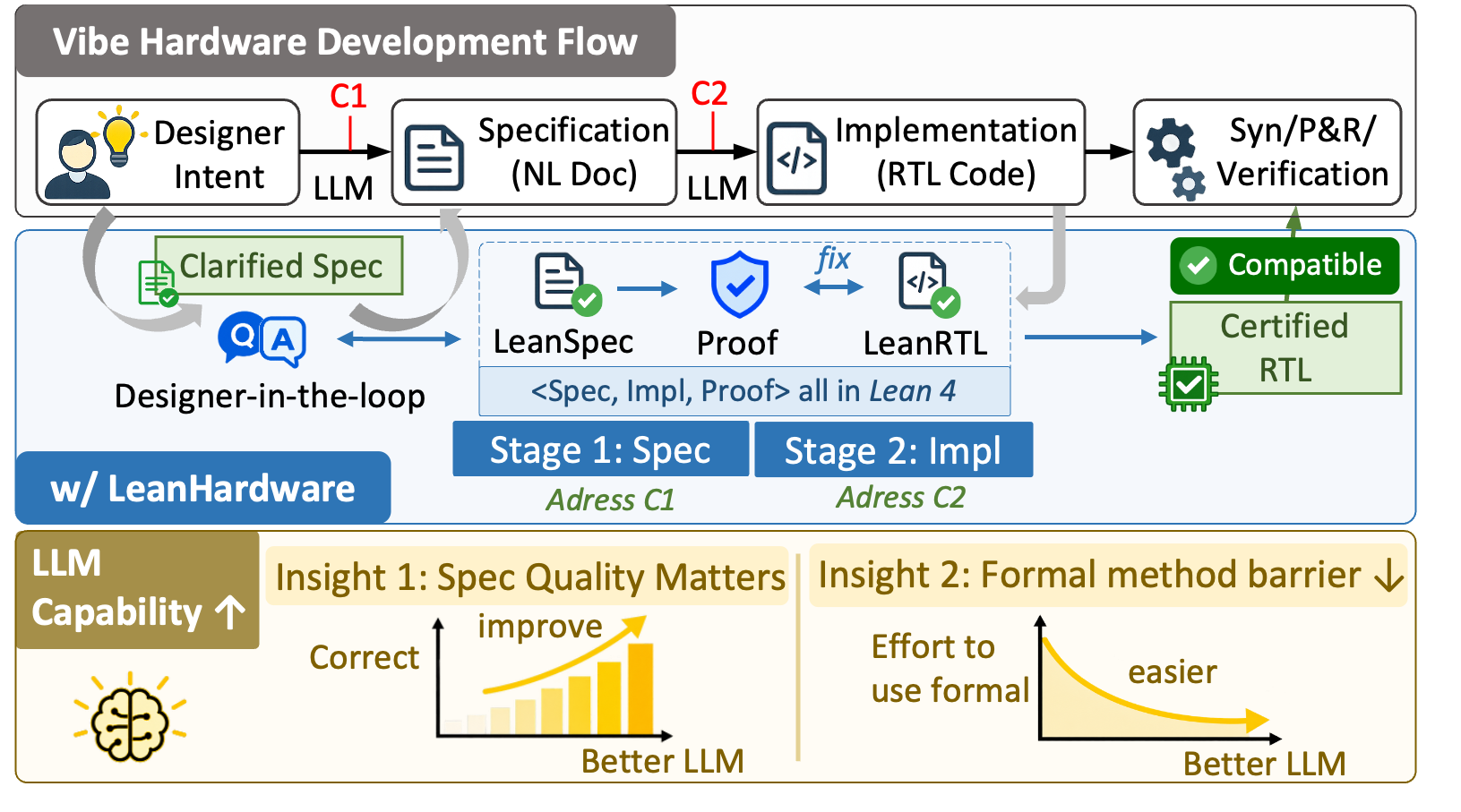}
  \vspace{-.25in}
  \caption{\sys provides end-to-end formal assurance for AI-native hardware development by addressing specification and implementation errors within a unified Lean~4 framework.}
  \label{fig:motivation}
  \vspace{-.2in}
\end{figure}

\textbf{Generating RTL is becoming easier, but ensuring
its correctness remains a fundamental challenge.} 
Prior work on LLM-based RTL generation has explored
prompting~\cite{chang2023chipgpt,thakur2024verigen},
post-training~\cite{liu2024rtlcoder,chang2024data,
zhao2025codev,wang2025large}, and intermediate
representations~\cite{cheng2026hint,yin2026cppl}
to improve RTL generation.
As general-purpose LLMs become increasingly capable,
the relative gains of these task-specific techniques
may diminish.
Nevertheless, stronger generation capability alone
cannot ensure that RTL faithfully implements designer intent.
This requires addressing two correctness gaps:
specification alignment and implementation correctness, as demonstrated in~\Cref{fig:motivation}.
\looseness=-1

\textbf{Challenge 1: Ensuring specification alignment
with designer intent.}
Natural-language specifications may not accurately capture
the designer's intended behavior.
Most existing RTL generation methods treat these specifications
as fixed inputs and correctness targets.
However, they may contain ambiguities, missing requirements,
or contradictions, leaving the intended behavior unclear
or open to multiple interpretations.
Recent studies have begun improving specification quality through
LLM-based review~\cite{li2025specllm},
revision~\cite{kong2026progressive,zhao2026vclare},
and feedback from generated RTL~\cite{bing2026speclens}.
However, LLM-based specification revision may introduce
assumptions about unspecified behavior without confirming
them with the designer.
Furthermore, textual reasoning alone provides limited
behavioral evidence to distinguish alternative interpretations
and clarify the designer's intent.
\looseness=-1

\textbf{Challenge 2: Providing strong formal assurance
while preserving direct RTL generation.}
Even as LLMs become increasingly capable of generating RTL,
independent verification remains essential to ensure correctness.
Recent studies have incorporated verification into RTL
generation and correction.
Simulation-based methods use testbench
feedback~\cite{ho2025verilogcoder,yu2026agentic}%
\footnote{Some methods~\cite{yu2026agentic} use golden
testbenches for iterative RTL generation and correction.
In our setting, golden testbenches are used only for
final evaluation, not as generation or correction feedback.}
but cover only tested input sequences.
Formal verification offers stronger
guarantees~\cite{tran2026open,liu2026veri,muller2026llm,
li2026formalrtl,xiong2026cktformalizer,
li2026interpretable,jha2025proof2silicon},
but existing methods face a trade-off between proof strength
and compatibility with direct RTL generation workflows.
We compare their proof strength along two dimensions:
\emph{(1) proof target}, ranging from selected properties
to a complete behavioral reference model, and
\emph{(2) proof scope}, ranging from bounded checking
to unbounded correctness guarantees.
As summarized in~\Cref{tbl:work}, methods preserving direct
RTL generation often provide limited formal assurance,
such as property-based checking or bounded
verification~\cite{tran2026open,liu2026veri,muller2026llm,
li2026formalrtl,wang2026correctrtl}.
Methods offering stronger guarantees may require specialized
representations or generation
procedures~\cite{xiong2026cktformalizer,jha2025proof2silicon,
li2026interpretable}, limiting their compatibility with
existing RTL generation workflows.
\looseness=-1

\begin{figure}[!t]
\centering
% \vspace{-.3in}
\includegraphics[width=\linewidth]{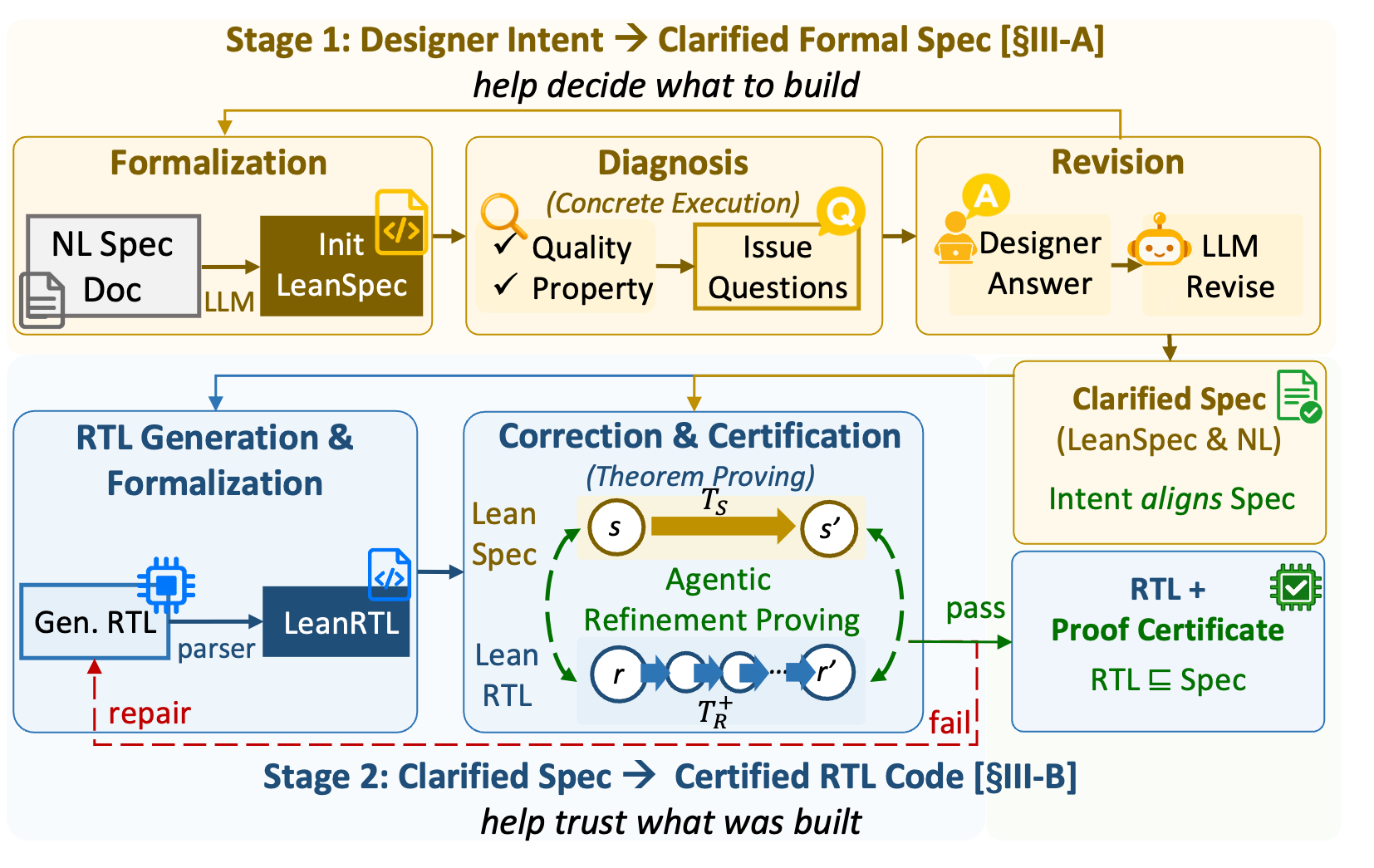}
\vspace{-.25in}
\caption{Overview of the two-stage \sys workflow:
(1) specification formalization and designer intent
clarification, and (2) proof-guided RTL generation
and certification.}
\label{fig:workflow}
\vspace{-.2in}
\end{figure}

To address these challenges, we present \texttt{\textbf{\sys}}\footnote{\sys framework and the clarified benchmarks are open-sourced at \url{https://hkust-zhiyao.github.io/LeanHardware/} (website).},
a formal-methods-based framework for end-to-end assurance
from designer intent to AI-generated RTL, as shown in~\Cref{fig:workflow}.
\sys combines \textit{execution-guided specification clarification}
with \textit{proof-guided RTL implementation} in a unified Lean~4 framework.
It uses a human-in-the-loop process to clarify specifications,
then directly generates Verilog from the clarified specification,
and formally verifies the generated RTL through theorem proving.

Our key insight is to make formal methods the foundation
of AI-driven hardware development from designer intent to RTL,
connecting specification clarification, RTL generation,
proof-guided correction, and correctness certification
within a unified framework.
This enables a paradigm shift in designer--agent interaction,
moving it upstream to specification clarification,
where an executable formal specification is established
as the fixed reference for subsequent RTL development.
The resulting assurance is twofold:
designer validation establishes intent alignment,
while machine-checked refinement proofs establish
implementation correctness.
The two stages are described as follows.\looseness=-1

\textbf{Stage~1: Execution-guided intent clarification.}
We formulate specification clarification as an execution-guided diagnosis problem over alternative formal interpretations:
\textit{(1) Formalization.}
The LLM generates candidate \leanspec models representing different interpretations of natural-language requirements.
\textit{(2) Diagnosis.}
\sys executes the candidate models under concrete input stimuli
to identify ambiguity, incompleteness, and contradiction
through their observed behaviors.
The LLM then generates targeted clarification questions
based on the diagnostic evidence.
\textit{(3) Revision.}
The designer clarifies the intended behavior, and the LLM updates the natural-language specification and \leanspec.
This stage provides two key advantages:\looseness=-1
\begin{itemize}
\item \textit{Evidence-grounded clarification.}
Concrete execution  reveals behavioral differences
between alternative interpretations,
providing evidence for targeted clarification questions.
\item \textit{Designer-aligned specification.}
Designer feedback resolves uncertainty and establishes an executable reference model.
\end{itemize}

\begin{table}[t]
\centering
% \vspace{-.3in}
\caption{Comparison of representative approaches for
specification clarification, formalization, and RTL
correctness assurance.}
\vspace{-.05in}
\label{tbl:work}
\setlength{\tabcolsep}{2.6pt}
\renewcommand{\arraystretch}{1.08}
\small
\resizebox{\columnwidth}{!}{
\begin{tabular}{llccccc}
\toprule
\multicolumn{2}{c}{\textbf{Method}} &
\shortstack{\textbf{Clarify}\\\textbf{Spec.}} &
\shortstack{\textbf{Formalize}\\\textbf{Spec.}} &
\shortstack{\textbf{Proof}\\\textbf{Target}} &
\shortstack{\textbf{Proof}\\\textbf{Scope}} &
\shortstack{\textbf{Direct}\\\textbf{RTL}} \\
\midrule

\multicolumn{2}{l}{
    Prompting / Post-training~\cite{
    chang2023chipgpt,thakur2024verigen,
    liu2024rtlcoder,chang2024data,
    zhao2025codev,wang2025large}}
& -- & -- & -- & -- & \checkmark \\

\multicolumn{2}{l}{
    IR-based Gen.~\cite{cheng2026hint,yin2026cppl}}
& -- & -- & -- & -- & -- \\

\multicolumn{2}{l}{
    Simulation-guided Repair~\cite{ho2025verilogcoder}}
& -- & -- & -- & -- & \checkmark \\

\multicolumn{2}{l}{
    Spec. Clarification~\cite{
    li2025specllm,kong2026progressive,
    zhao2026vclare,bing2026speclens}}
& $\triangle$ & -- & -- & -- & \checkmark \\

\midrule \midrule

\multirow{5}{*}{\textbf{\shortstack{Formal-\\based}}}
& \shortstack{Property-based\\Repair~\cite{
tran2026open,liu2026veri,muller2026llm,wang2026correctrtl}}
& -- & $\triangle$ & Prop.
& \shortstack{Bnd. /\\Unb.}
& \checkmark \\
& Proof2Silicon~\cite{jha2025proof2silicon}$^\ast$
& -- & -- & Prop.
& Unb.
& -- \\
& FormalRTL~\cite{li2026formalrtl}
& -- & \checkmark & Ref.
& Bnd.
& \checkmark \\

& CktFormalizer~\cite{xiong2026cktformalizer}
& -- & $\triangle$ & Prop.
& Unb.$^\dagger$
& -- \\

& Li et al.~\cite{li2026interpretable}
& -- & \checkmark & Ref.
& Unb.$^\ddagger$
& -- \\

\rowcolor{leansilicon}
& \textbf{\sys}
& \checkmark
& \checkmark
& \textbf{Ref.}
& \textbf{Unb.}
& \checkmark \\

\bottomrule
\end{tabular}
}
\vspace{1pt}
\scriptsize
\checkmark: yes; $\triangle$: partial; --: no.\\
Prop.: property; Ref.: reference model;
Bnd.: bounded; Unb.: unbounded.
\begin{tablenotes}\scriptsize
\item  $^\ast$ Proof2Silicon~\cite{jha2025proof2silicon}
proves correctness for HLS designs rather than
directly for RTL.
\item $^\dagger$ CktFormalizer~\cite{xiong2026cktformalizer}
supports unbounded property proving and equivalence checking
between Lean-based RTL implementations before and after optimization.
\item $^\ddagger$ Li et al.~\cite{li2026interpretable}
establishes correctness through verified refinement
steps, rather than independently proving the final
RTL after generation.

\end{tablenotes}
\vspace{-.2in}
\end{table}

\textbf{Stage~2: Proof-guided RTL implementation.}
The finalized \leanspec serves as the formal correctness reference.
We introduce \lrtl, a Lean~4 representation of RTL semantics, and a deterministic translator to support formal verification of directly generated Verilog:
\textit{(1) RTL generation and formalization.}
The LLM directly generates Verilog from the clarified natural-language specification, which is translated into \lrtl.
\textit{(2) Agentic refinement proving.}
The LLM constructs refinement relations, invariants, and auxiliary lemmas to prove that \lrtl refines \leanspec, with proofs checked by Lean~4.
This stage provides two key advantages in proof strength:\looseness=-1
\begin{itemize}
    \item \textit{Reference-model-level proof target.}
    \sys verifies RTL against the more complete executable \leanspec reference model, covering behavior beyond selected properties.
    \item \textit{Unbounded proof scope.}
    Machine-checked refinement proofs provide correctness
certificates for arbitrary execution cycles,
without a fixed bound.
\end{itemize}

\textbf{Our evaluation demonstrates the effectiveness of \sys
across 329 designs from four RTL generation benchmarks.}
\sys achieves functional correctness rates of
\textbf{98\%, 98\%, 94\%, and 91\%} on VerilogEval,
RTLLM, CVDP, and ChipBench, respectively, with complete
refinement proofs for \textbf{79.0\%} and \textbf{92.1\%}
of designs against cycle-level and transaction-level
specifications, respectively.
Our evaluation highlights two findings:
\begin{itemize}
    \item \textit{Growing importance of specification quality.}
    As RTL generators become more capable, specification
    quality contributes increasingly to end-to-end correctness.
    \item \textit{Making formal methods native to hardware development.}
    Formal verification can become an integral part of
AI-driven hardware development through agentic theorem proving.
\end{itemize}

\section{Background and Related Work}
\label{sec:background}

Formal methods have been widely used in hardware verification,
such as model checking~\cite{clarke2009model,mann2021pono} and theorem
proving~\cite{gordon1988hol,choi2017kami}.
Traditionally, applying these techniques requires
substantial human expertise and manual effort. Recent advances in LLM agents are significantly reducing these barriers, enabling more automated formal verification in hardware development.

\begin{figure*}[!t]
\centering
% \vspace{-.3in}
\includegraphics[width=\linewidth]{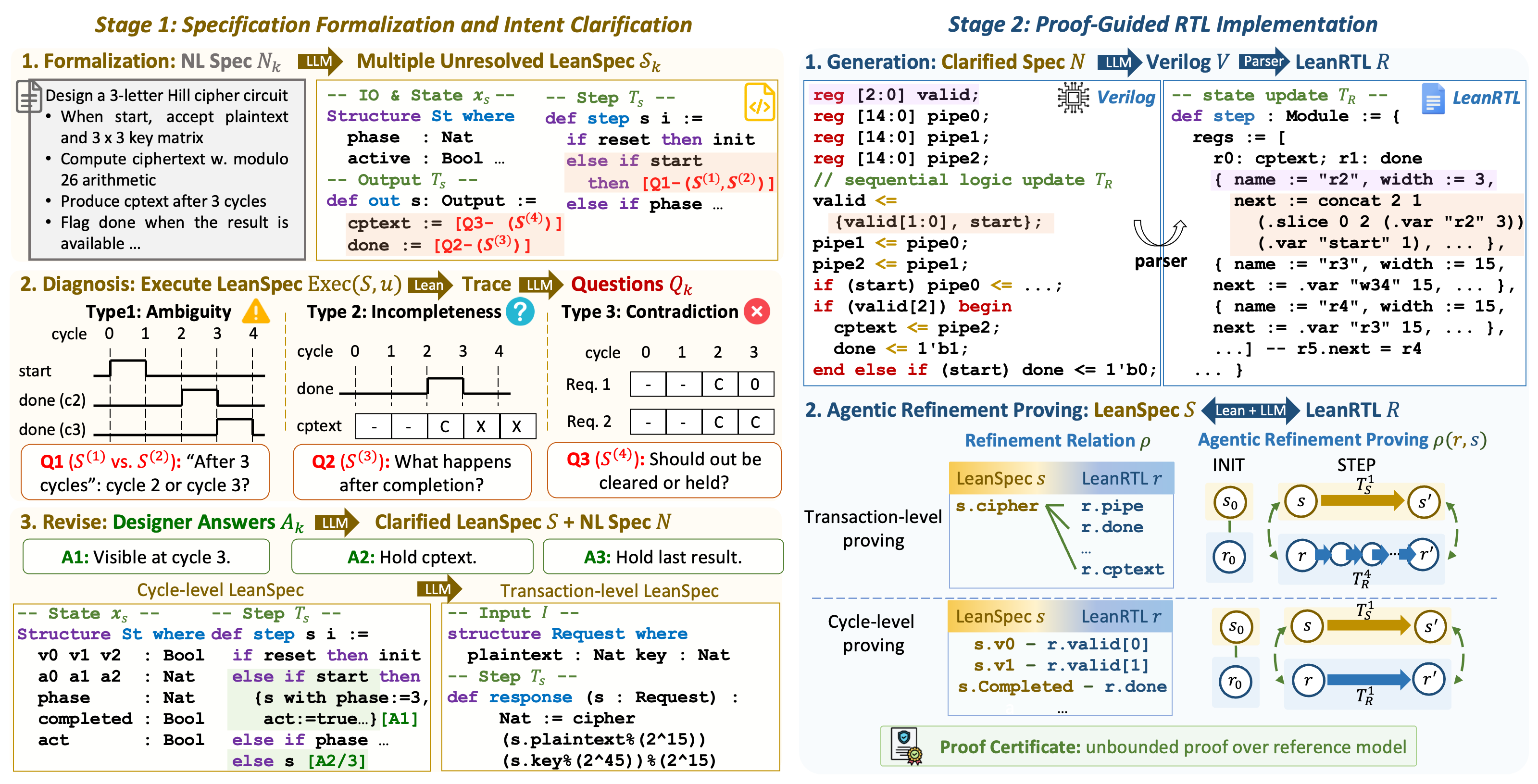}
\vspace{-.25in}
\caption{\sys framework illustrated with a Hill cipher design
from the CVDP benchmark.
Stage~1 uses executable \leanspec models and designer feedback
to resolve specification ambiguity, incompleteness, and contradiction.
Stage~2 generates Verilog, translates it into \lrtl, and proves
refinement against the clarified \leanspec reference.}
\label{fig:method}
\vspace{-.2in}
\end{figure*}

\subsection{Lean~4 and Agentic Theorem Proving}

Lean~4~\cite{moura2021lean} is an interactive theorem prover
and functional programming language supporting executable
programs and machine-checked proofs.
Its trusted kernel checks proof terms to verify formal theorems.
Recent advances in LLM-based auto-formalization~\cite{wu2022autoformalization}
and agentic theorem proving~\cite{yang2023leandojo,kumarappan2025leanagent}
are reducing manual effort by enabling agents to formalize
problems and construct proofs using Lean feedback.

Recent studies have also started to apply Lean~4 to hardware verification. For example, CktFormalizer~\cite{xiong2026cktformalizer}
uses a Lean-based hardware representation for RTL generation,
supporting property verification and circuit equivalence proving,
but with limited compatibility with direct RTL generation
and a narrower verification target.
CircuitProver~\cite{yang2026circuitprover} and
RTL2Lean~\cite{lyu2026rtl2lean} focus on verifying selected
RTL properties.
These methods do not address specification clarification,
and their proofs focus on selected properties or implementation
equivalence rather than complete refinement against an
independent behavioral reference model.
In comparison, \sys combines designer-guided specification
clarification with RTL refinement proving in Lean~4 while
preserving direct RTL generation.

\subsection{Hardware Refinement Checking}

Refinement checking verifies that an implementation preserves
the behavior of a higher-level specification while allowing
different internal state representations~\cite{kundu2007automated,huang2018instruction,fang2023r}.
Both models can be represented as state-transition systems
connected by a refinement relation.
One specification transition may correspond to multiple
implementation transitions.
Correctness is established by proving that the implementation's
observable behavior conforms to the specification.

\section{\sys Methodology}
\label{sec:overview}

\Cref{fig:workflow} illustrates the two-stage \sys workflow.
Stage~1 clarifies the original natural-language specification
$N_0$ into a revised specification $N$ and an executable
\leanspec model $S$ through designer interaction.
Stage~2 directly generates Verilog $V$ from $N$, translates
it into \lrtl $R$, and proves that $R$ refines $S$:
\begin{equation}
\begin{aligned}
\text{Stage 1:}\quad
&N_0
\xrightarrow[\mathcal{I}]{\mathrm{Clarify}}
(N,S),
\qquad
\text{Goal:}\quad\operatorname{Aligned}(N,S,\mathcal{I}),\\
\text{Stage 2:}\quad
&N
\xrightarrow{\mathrm{Generate}}
V
\xrightarrow{\mathrm{Translate}}
R,
\qquad
\text{Goal:}\quad
R\refines S .
\end{aligned}
\label{eq:overall-flow}
\end{equation}

% ============================================================
\subsection{Stage~1: Specification Formalization and Intent Clarification}
\label{sec:stage1}

As shown in~\Cref{fig:method}, Stage~1 produces a clarified natural-language specification
$N$ and an executable \leanspec model $S$ through iterative
designer clarification.
At each round $k$, the LLM formalizes the current specification
$N_k$ into candidate \leanspec models $\mathcal{S}_k$,
diagnoses specification issues through concrete execution,
and generates clarification questions $Q_k$.
The designer's answers $A_k$ guide the revision of $N_k$:\looseness=-1
\begin{equation}
N_k
\xrightarrow[\mathrm{formalize}]{\mathrm{LLM}}
\mathcal{S}_k
\xrightarrow[\mathrm{diagnose}]{\mathrm{Lean/LLM}}
Q_k
\xrightarrow[\mathrm{clarify}]{\mathrm{Designer}}
A_k
\xrightarrow[\mathrm{revise}]{\mathrm{LLM}}
N_{k+1}.
\label{eq:spec-loop}
\end{equation}
The process repeats until the identified issues are
resolved or intentionally left open as implementation choices.
% The finalized pair $(N,S)$ is then frozen for Stage~2,
% with the remaining design freedom captured in \leanspec.
The finalized pair $(N,S)$ is frozen for Stage~2.

\subsubsection{Formalization}

\textit{Translating natural-language requirements into multiple
executable formal models.}
Given $N_k$, the LLM explores different interpretations of
uncertain requirements and formalizes them into executable
\leanspec candidates:
\begin{equation}
\begin{aligned}
N_k
\xrightarrow[\mathrm{formalize}]{\mathrm{LLM}}
\mathcal{S}_k
&=
\left\{
S^{(1)},S^{(2)},\ldots,S^{(m)}
\right\}_k,\\
S^{(j)}
&=
\left(
I,\,
O,\,
\mathbf{x}_S^{(j)},\,
T_S^{(j)}
\right).
\end{aligned}
\label{eq:multispec}
\end{equation}
Here, $I$ and $O$ denote the input and output ports,
$\mathbf{x}_S^{(j)}$ denotes the abstract specification
state variables, and $T_S^{(j)}$ defines state and
output updates.
A \leanspec state $s$ contains the current values of
$\mathbf{x}_S^{(j)}$ and the output variables $O$.

The LLM preserves explicitly specified behavior while
representing uncertain requirements through alternative
interpretations or unresolved behavior.
Lean checks that each candidate is well typed and executable.
These candidates provide the basis for subsequent
execution-based diagnosis.

\subsubsection{Diagnosis}

\textit{Exposing specification issues through concrete
behavioral evidence.}
The LLM proposes concrete input sequences $u$ to expose
uncertain or inconsistent behavior.\footnote{We currently use the LLM to generate
input stimuli for executing candidate \leanspec models;
systematic input generation is left for future work.}
Lean evaluates the candidate models on these inputs
to identify their allowed observations.
Let $\mathrm{Exec}(S,u)$ denote the set of observations
allowed by \leanspec model $S$ under input sequence $u$.

\textbf{Execution-based diagnosis.}
We target three types of specification issues:
\emph{ambiguity}, \emph{contradiction}, and
\emph{incompleteness}.
Lean checks the proposed inputs against the following
diagnosis conditions:
\begin{equation}
\begin{aligned}
\textit{Ambiguity:}\quad
&\mathrm{Exec}(S_i,u)\neq\mathrm{Exec}(S_j,u),\\
\textit{Incompleteness:}\quad
&|\mathrm{Exec}(S_i,u)|>1,\\
\textit{Contradiction:}\quad
&\mathrm{Exec}(S_i,u)=\varnothing.
\end{aligned}
\label{eq:spec-diagnosis}
\end{equation}

For \emph{ambiguity}, different candidate \leanspec models
allow different observations under the same input,
revealing alternative interpretations that require clarification.
For \emph{incompleteness}, unspecified behavior allows
multiple observations, prompting the designer to define
the missing requirements.
For \emph{contradiction}, conflicting requirements
admit no valid observation under a legal input,
requiring the designer to resolve the inconsistency.

The LLM analyzes the diagnostic evidence together with
$N_k$ to generate targeted clarification questions $Q_k$.
These questions ask the designer to select an intended
interpretation, resolve conflicting requirements,
or specify missing behavior.

\subsubsection{Revision}

\textit{Incorporating designer feedback and validating
the revised specification.}
The designer answers $Q_k$ in natural language,
and the LLM incorporates the answers $A_k$ into
$N_{k+1}$ and the corresponding \leanspec candidates.

\textbf{Specification consistency checking.}
After clarification, the LLM derives functional
properties from the revised specification $N$
and formalizes them as Lean theorems over $S$.
An LLM proving agent constructs the required
invariants and auxiliary lemmas and proves these
properties in Lean~4, following prior agentic
theorem-proving approaches
~\cite{yang2026circuitprover,lyu2026rtl2lean}.
Proof failures guide further revision before
$(N,S)$ is finalized and frozen.

\textbf{Transaction-level abstraction.}
The \leanspec models used during clarification describe
cycle-level behavior, including state transitions, timing,
and interface outputs.
After clarification, the LLM agent derives a transaction-level
abstraction $S_T$ from the finalized cycle-level model $S_C$,
capturing the behavior of complete operations while abstracting
intermediate cycle-level transitions.
To verify their consistency, the agent constructs a refinement
proof $S_C \refines S_T$, which is independently checked by
the Lean kernel.
Both $S_C$ and $S_T$ serve as formal reference models
for Stage~2 refinement proving.

% ============================================================
\subsection{Stage~2: Proof-Guided RTL Implementation}
\label{sec:stage2}

As shown in~\Cref{fig:method}, Stage~2 directly generates Verilog from the clarified
natural-language specification $N$, while keeping
\leanspec $S$ fixed as the formal reference.
The generated Verilog is translated into \lrtl,
and an LLM proving agent establishes refinement
against $S$.

\subsubsection{RTL Generation and Formalization}
\label{sec:leanrtl}

\textit{Generating Verilog and translating it into
a formal RTL representation in Lean~4.}
The LLM directly generates Verilog $V$ from the
clarified specification $N$.
We introduce \lrtl, a Lean~4 representation of
RTL semantics, and a deterministic translator
that converts $V$ into a formal implementation
model $R$.\looseness=-1

\textbf{LeanRTL representation.}
A \lrtl model is defined as
\begin{equation}
R =
\left(
I,\,
O,\,
\mathbf{x}_R,\,
T_R
\right),
\label{eq:leanrtl-model}
\end{equation}
where $I$ and $O$ are the external interfaces
shared with \leanspec,
$\mathbf{x}_R$ denotes the concrete RTL state
variables, and $T_R$ defines cycle-level
state updates.
A \lrtl state $r$ contains the values of
$\mathbf{x}_R$ and the output variables $O$.

\lrtl represents registers, combinational logic,
and bit-vector operations at the word level while
preserving bit-level operations when needed for
exact RTL reasoning.
This retains the RTL structure for theorem proving
and cross-abstraction reasoning, without flattening
the design into a purely bit-level representation
such as AIGER~\cite{biere2007aiger}.\looseness=-1

\textbf{Verilog-to-\lrtl translation and validation.}
The translator maps RTL state elements to
\lrtl state variables and converts combinational
and sequential logic into Lean transition semantics.
We validate the translation through round-trip
equivalence.
Specifically, $V$ is translated into \lrtl $R$
and converted back into Verilog $V'$:\looseness=-1
\begin{equation}
V
\xrightarrow{\mathrm{Translate}}
R
\xrightarrow{\mathrm{Translate'}}
V',
\qquad
V \equiv V'.
\label{eq:roundtrip}
\end{equation}
We then check sequential equivalence between $V$ and
$V'$ using commercial EDA tools.

\subsubsection{Agentic Refinement Proving}
\label{sec:refine}

\textit{Proving that the \lrtl implementation
refines the clarified \leanspec.}

\textbf{Refinement relation.}
Our goal is to prove that the \lrtl model $R$ refines
the \leanspec model $S$, represented at either the
transaction level ($S_T$) or cycle level ($S_C$).
Both models share the same external interfaces $(I,O)$
but may use different internal state representations.
The LLM constructs a design-specific refinement relation
$\rho(s,r)$ between the abstract specification state $s$
and concrete RTL state $r$.
For cycle-level specifications, the relation connects
states at each clock cycle.
For transaction-level specifications, it connects states
at transaction boundaries, allowing multiple RTL cycles
per abstract transition.
The relation also captures the required consistency of
observable outputs.
Each refinement proof specifies its initial-state
assumptions, legal input protocol, and output observation
points, which define the scope of its correctness guarantee.

\textbf{Refinement proof objective.}
The LLM proving agent establishes initialization and
inductive preservation of the refinement relation:
\begin{equation}
\begin{aligned}
\textsc{Init:}\quad
&\mathrm{Init}(s,r)\Rightarrow\rho(s,r),\\
\textsc{Step:}\quad
&\rho(s,r)\land T_R^{+}(r,r')
\Rightarrow
\exists s':
T_S(s,s')\land\rho(s',r').
\end{aligned}
\label{eq:refinement-proof}
\end{equation}
Here, $\mathrm{Init}(s,r)$ specifies the initial-state
correspondence between \leanspec and \lrtl,
typically established through reset.
$T_R^{+}(r,r')$ denotes a complete aligned RTL execution
under the specified input protocol, while $T_S(s,s')$
denotes the corresponding abstract transition.
For $S_C$, each aligned execution spans one RTL cycle;
for $S_T$, it may span multiple RTL cycles.
The proof establishes refinement over arbitrary finite
execution traces under the specified verification protocol.

\textbf{Scalable proof construction.}
Given $S$ and $R$, the LLM agent constructs
the required refinement proof using Lean~4
feedback to develop invariants and auxiliary
lemmas.
To improve scalability, \sys uses two techniques.
\emph{Compositional proof reuse} reuses local
lemmas and component-level semantic summaries
in larger refinement proofs.
\emph{Cross-abstraction transformation}
moves proof obligations between word-level
abstractions and bit-level RTL semantics,
supporting higher-level reasoning while
preserving exact RTL behavior.\looseness=-1

\textbf{Proof-guided correction and certification.}
When a proof fails, the agent analyzes the
failure and updates the proof or RTL implementation.
RTL modifications are reflected in the
corresponding \lrtl model and proof obligations,
while the clarified \leanspec $S$ remains fixed.
The completed refinement proof is checked by
the Lean kernel and serves as a machine-checkable
certificate of $R\refines S$.

\begin{table}[!t]
\centering
% \vspace{-.2in}
\caption{Functional correctness on four representative RTL generation benchmarks.}
\label{tab:mainresults}
\footnotesize
\setlength{\tabcolsep}{2.2pt}
\renewcommand{\arraystretch}{1.05}

\resizebox{\columnwidth}{!}{%
\begin{tabular}{@{}llcccc@{}}
\toprule
&
\textbf{Method}
&
\textbf{VerilogEval}
&
\textbf{RTLLM}
&
\textbf{CVDP}
&
\textbf{ChipBench}
\\
\midrule

\multirow{5}{*}{\shortstack{\textbf{Original}\\\textbf{Spec}$^\star$}}
&
Vanilla LLM
&
\textbf{92\%} & 76\% & \textbf{59\%} & 44\%
\\

&
FormalRTL
&
\textbf{92\%} & 76\% & \textbf{59\%} & \textbf{45\%}
\\

&
CktFormalizer
&
79\% & 68\% & 54\% & 38\%
\\

&
Single-shot SOTA$^\dagger$
&
87\% & 72\% & 50\% & 32\%
\\

&
\cellcolor{leansilicon}\textbf{Ours w/o clarif.}
&
\textbf{92\%} & \textbf{77\%} & \textbf{59\%} & 44\%
\\

\midrule

\multirow{3}{*}{\shortstack{\textbf{Clarified}\\\textbf{Spec}}}
&
LLM Review
&
95\% & 94\% & 90\% & 87\%
\\

&
SpecLens
&
92\% & 82\% & 67\% & 64\%
\\

&
\cellcolor{leansilicon}\textbf{\sys (ours)$^{\ddagger}$}
&
\textbf{98\%}
&
\textbf{98\%}
&
\textbf{94\%}
&
\textbf{91\%}
\\

\bottomrule
\end{tabular}%
}

\vspace{-1pt}
\begin{tablenotes}\footnotesize
\item $^\star$ These results use the original benchmarks without corrections.
\item $^\dagger$ Single-shot SOTA results are taken directly from the original papers.
\item $^\ddagger$ Our proving mainly provides machine-checked certificates, with no further improvement in functional pass rates under the SOTA LLM model.
\end{tablenotes}
\vspace{-1pt}
\end{table}

\section{Experimental Results}
\label{sec:expr}

Our evaluation answers the following questions:
\begin{itemize}
    \item[\textit{\underline{Q1}.}]
    How much does \sys improve end-to-end RTL generation correctness in vibe
    hardware development?
    (\S\ref{sec:e2e})

    \item[\textit{\underline{Q2}.}]
    How well does Stage~1 clarify natural-language specifications and produce
    reliable executable formal specifications?
    (\S\ref{sec:specresults})

    \item[\textit{\underline{Q3}.}]
    How well does Stage~2 provide complete formal assurance for generated RTL?
    (\S\ref{sec:proofresults})

    \item[\textit{\underline{Q4}.}]
    What runtime and token overhead does \sys introduce?
    (\S\ref{sec:runtime})
\end{itemize}

% ============================================================

\subsection{Experimental Setup}
\label{sec:setup}

\textbf{Benchmarks and evaluation protocol.}
We evaluate \sys on four RTL generation benchmarks:
VerilogEval~\cite{pinckney2025revisiting},
RTLLM~\cite{liu2024openllm},
CVDP~\cite{pinckney2025comprehensive},
and ChipBench~\cite{yu2026chipbench},
covering 329 designs.
For CVDP and ChipBench, we target only their
specification-to-RTL generation tasks.
Benchmark testbenches and simulation results are not used
for generation or correction feedback; final RTL is evaluated
using each benchmark's official simulator and reference testbench.

\textbf{Designer-feedback protocol.}
Since benchmark specifications have no accessible human designers,
we use a separate oracle with access to the hidden reference RTL
to simulate designer feedback.
The oracle answers targeted clarification questions based on
the reference behavior, without proactively revealing
additional information, RTL code, or implementation details.
The generation and proving agents have no direct access
to the hidden reference RTL.
This setup enables reference-based clarification while
keeping the implementation hidden from the main workflow.

\begin{figure}[!t]
\centering
% \vspace{-.3in}
\includegraphics[width=\linewidth]{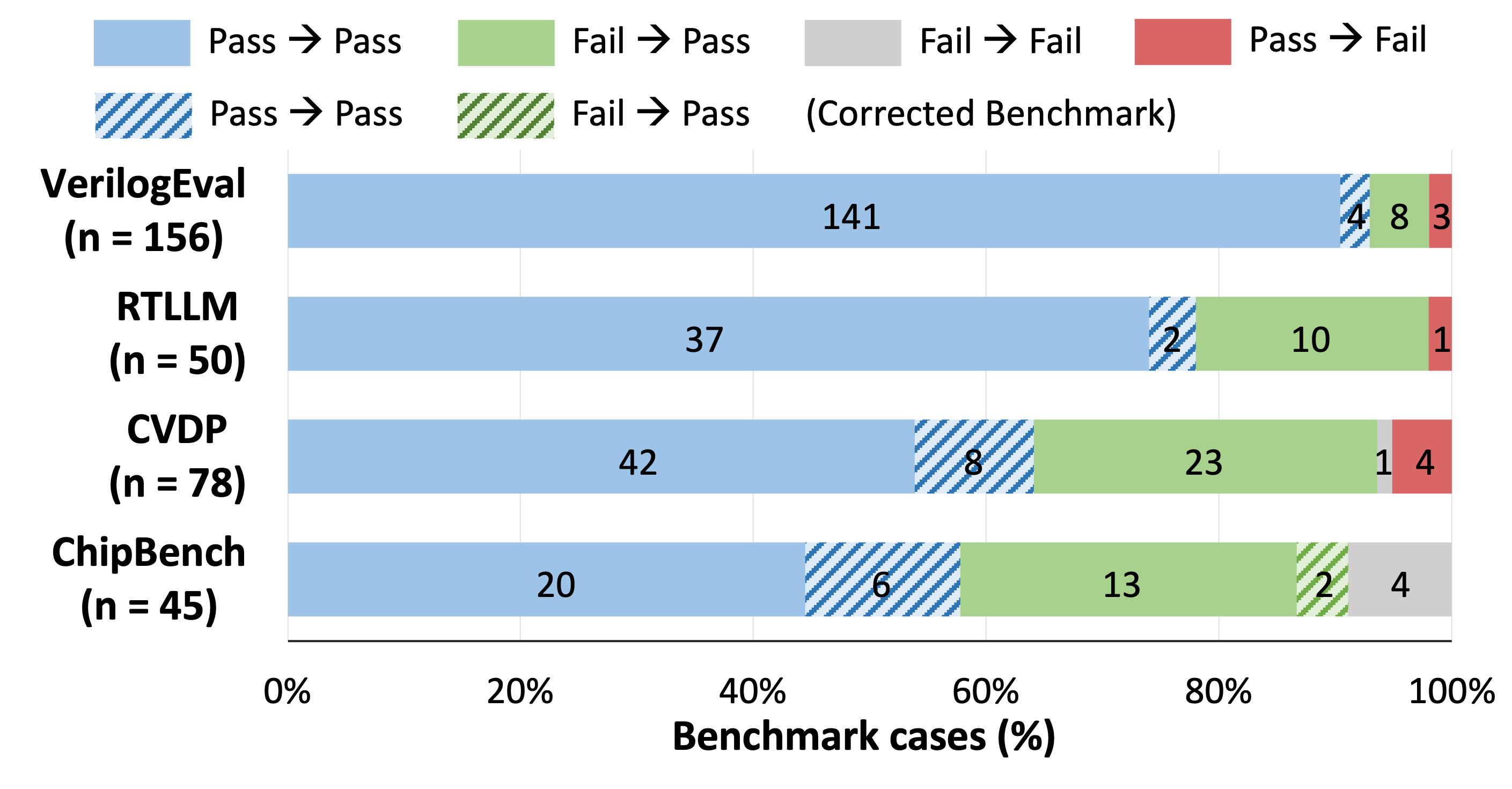}
\vspace{-.2in}
\caption{RTL generation results before and after \sys specification clarification.}
\vspace{-.1in}
\label{fig:bench}
\end{figure}

\textbf{\sys implementation details.}
We implement \sys using gpt-5.6-sol through the Codex CLI.
All compared methods use the same backbone LLM and generation
budget unless otherwise stated.
Lean~4.29.0 is used for specification checking and theorem proving.
Our developed parser translates synthesizable Verilog into
word-level \lrtl models, covering combinational logic and sequential registers, including common reset and memory constructs.
Across 329 designs, 326 (99.1\%) are successfully imported into Lean.
We further validate the translation through round-trip sequential
equivalence using Cadence Jasper SEC.\looseness=-1

% ============================================================
\subsection{End-to-End Effectiveness of \sys}
\label{sec:e2e}

\textbf{Comparison with existing methods.}
Specification clarification brings larger gains
than implementation-side correction for strong RTL generators.
\Cref{tab:mainresults} compares \sys with existing RTL generation
and specification-improvement methods.
Under the original specifications, formal-guided methods achieve
pass rates close to the vanilla LLM.
Specification-improvement methods provide larger gains through
LLM-based reasoning, while \sys further improves correctness
through execution-based behavioral evidence and designer clarification.
Its gains are particularly pronounced on CVDP and ChipBench,
highlighting the importance of specification quality for complex designs.

% ============================================================
\subsection{Evaluation of Stage~1: Specification Clarification Quality}
\label{sec:specresults}

\textbf{Impact of specification clarification.}
Specification quality remains a major bottleneck in RTL generation.
\Cref{fig:bench} shows the RTL outcomes across 329 designs,
including cases with corrected benchmark references.
Among the 329 designs, 260 (79.0\%) remain correct, 56 (17.0\%) improve from Fail to Pass, five (1.5\%) remain incorrect, and eight (2.4\%) regress from Pass to Fail. Overall, 56 of the 61 initially failing designs (91.8\%) become correct after specification clarification and benchmark-reference correction.
These results highlight the impact of specification uncertainty
and benchmark-reference quality on RTL correctness.\looseness=-1

\textbf{Specification diagnosis and revision.}
Missing behavioral requirements are the most common
specification issue.
\Cref{tbl:spec} summarizes the identified and resolved issues.
Here, \emph{fixed} counts issues resolved through clarification,
while \emph{changed} counts those leading to specification revisions.
Among 1,619 identified issues,
1,082 (66.8\%) concern missing behavioral requirements.
Stage~1 resolves 1,455 (89.9\%) of all identified issues,
including all identified issues in VerilogEval, RTLLM,
and ChipBench.
The remaining 164 unresolved issues occur in CVDP,
where no reference RTL is available to simulate designer feedback.
This highlights the importance of designer involvement
in resolving specification uncertainties.

\textbf{LeanSpec formalization correctness.}
Property proving provides an additional consistency check
for formalized specifications.
We derive functional properties from the clarified natural-language
specifications and prove them against the corresponding \leanspec models.
Across all benchmarks, 374 of 383 properties (97.7\%) are proved.
One formalization error is identified and corrected in CVDP,
while the remaining nine properties remain unproved.

\begin{table}[!t]
\centering
% \vspace{-.3in}
\caption{Stage~1 specification clarification.
Quality entries report found/fixed/changed counts; property entries report
proposed/proved counts. The last column counts specification revisions
triggered by errors exposed during property proving.}
\vspace{-.05in}

\begingroup
\scriptsize
\setlength{\tabcolsep}{2.5pt}
\renewcommand{\arraystretch}{1.15}

\resizebox{\columnwidth}{!}{%
\begin{tabular}{@{}lccccc@{}}
\toprule
\multirow{2}{*}{\textbf{Benchmark}}
& \multicolumn{3}{c}{\textbf{Quality}}
& \multicolumn{2}{c}{\textbf{Correctness}} \\
\cmidrule(lr){2-4}
\cmidrule(lr){5-6}

& Ambiguity
& Incomplete.
& Contradict.
& Properties
& Revisions \\
\midrule

VerilogEval & 64/64/20  & 228/228/228 & 53/53/12  & 189/187 & 0 \\
RTLLM       & 36/36/9   & 217/217/217 & 16/16/16  & 66/65   & 0 \\
CVDP        & 125/92/14 & 400/269/269 & 166/166/69 & 70/65   & 1 \\
ChipBench   & 34/34/7   & 237/237/237 & 43/43/35  & 58/57   & 0 \\

\bottomrule
\end{tabular}%
}

\endgroup
\label{tbl:spec}
\vspace{-.1in}
\end{table}

\begin{figure*}[!t]
\centering
% \vspace{-.3in}
\includegraphics[width=\linewidth]{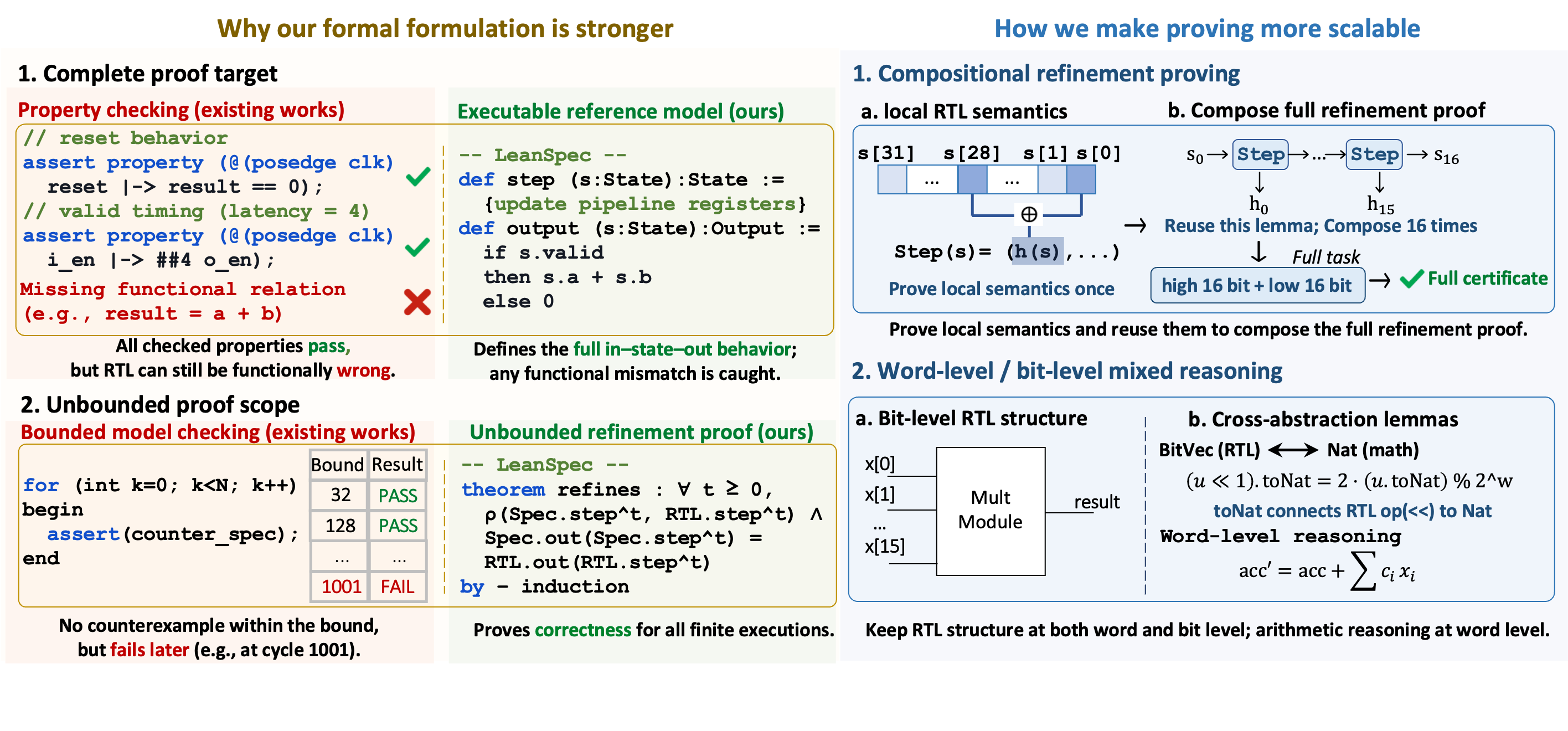}
\vspace{-.45in}
\caption{Case studies illustrating the strength of reference-model-level,
unbounded formal verification and the proof techniques used by \sys.
The left panels compare the verification target and temporal scope with
property-based bounded checking; the right panels illustrate compositional
proof reuse and cross-abstraction reasoning.}
\vspace{-.1in}
\label{fig:case1}
\end{figure*}

\textbf{Ablation study.}
Execution evidence and designer feedback both improve
specification clarification.
\Cref{fig:ablation}(a) compares \sys with three variants:
\emph{Original Spec}, which directly generates RTL from the original specification;
\emph{w/o Designer Feedback}, which lets the LLM resolve specification uncertainty without designer feedback; and \emph{w/o Lean}, which removes Lean-based execution evidence during clarification. \sys achieves 96\% RTL correctness, compared with 82\%, 85\%, and 91\%, respectively. These results demonstrate the importance of specification clarification, designer feedback, and execution-based diagnosis.\looseness=-1

% ============================================================

\subsection{Evaluation of Stage~2: Formal Verification Effectiveness}
\label{sec:proofresults}

\textbf{Certification coverage.}
\sys establishes unbounded refinement proofs across
specification and implementation levels.
As shown in \Cref{tbl:proof}, \sys proves consistency between
cycle-level and transaction-level specifications
($S_C \refines S_T$) for 296 of 329 designs (90.0\%).
For RTL verification, complete refinement proofs are established
for 260 designs (79.0\%) against cycle-level specifications
and 303 designs (92.1\%) against transaction-level specifications.
The latter abstracts intermediate cycle-level behavior and
allows verification at transaction boundaries.
Proof coverage is generally higher on VerilogEval and RTLLM
than on CVDP and ChipBench.
Remaining cases involve unresolved state correspondences,
complex logic, proof resource limits, and incomplete proof targets.\looseness=-1

\begin{figure}[!t]
\centering
\vspace{-.2in}
\includegraphics[width=\linewidth]{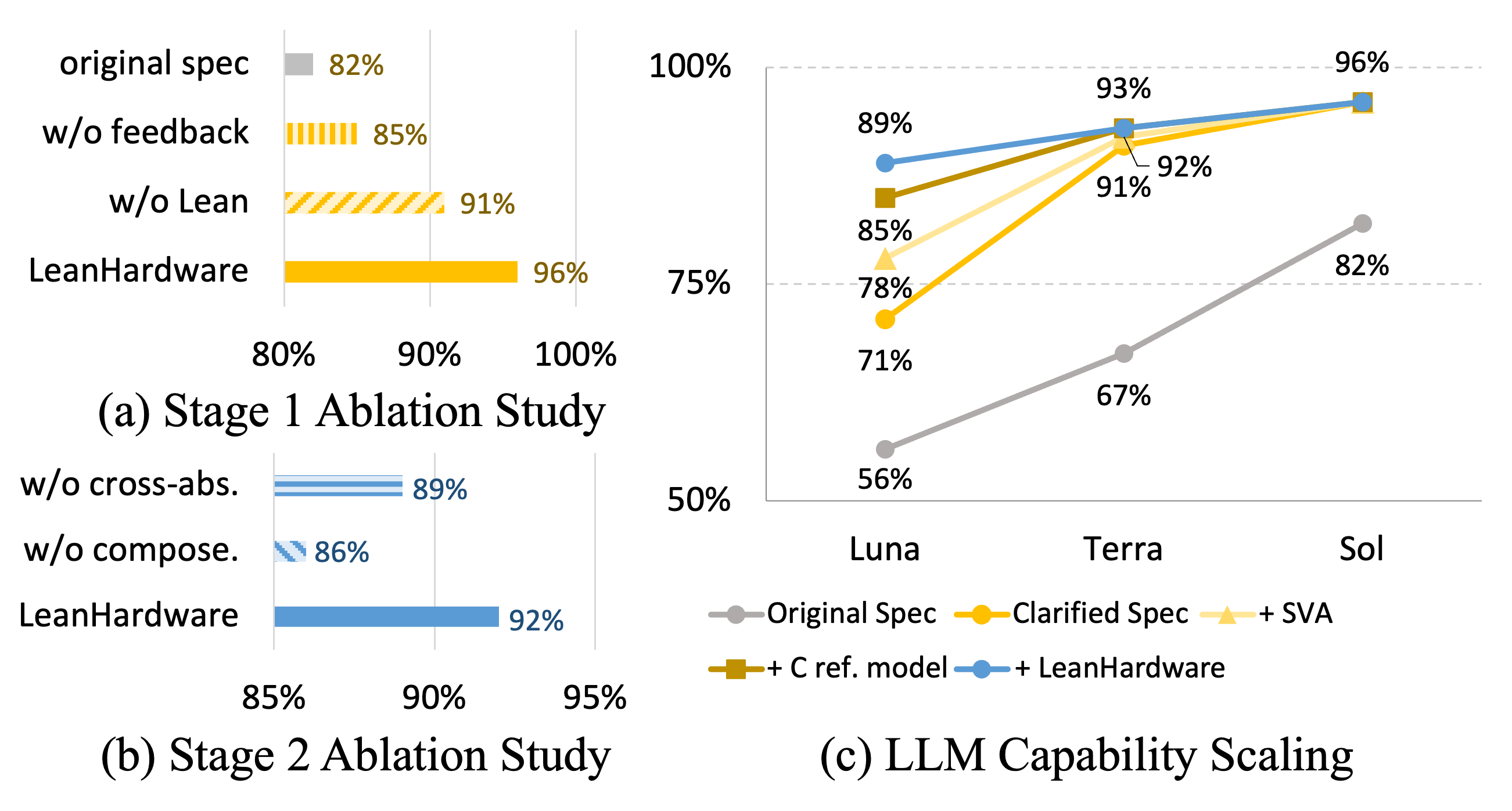}
\vspace{-.2in}
\caption{Ablation studies and LLM capability scaling.}
\vspace{-.2in}
\label{fig:ablation}
\end{figure}

\textbf{Ablation study.}
Compositional proof reuse and cross-abstraction
transformation improve refinement proof coverage.
\Cref{fig:ablation}(b) compares \sys with two variants.
Removing compositional proof reuse reduces the
complete-proof rate from 92\% to 86\%, while
removing cross-abstraction transformation
reduces it to 89\%.
The larger drop without compositional reuse
highlights the benefit of reusing local lemmas
in refinement proving.

\textbf{Proof-guided RTL correction and certification.}
Proof-guided correction benefits weaker RTL generators,
while stronger models primarily benefit from specification
clarification.
\Cref{fig:ablation}(c) compares RTL correctness across three LLM
backbones with different capabilities.
For Luna, specification clarification improves correctness
from 56\% to 71\%, while SVA-guided correction~\cite{wang2026correctrtl},
C reference-model feedback~\cite{li2026formalrtl}, and \sys
further improve it to 78\%, 85\%, and 89\%, respectively.
The complete reference-model-level proof target and
unbounded scope of \sys enable further error correction.
For the stronger Terra and Sol models, clarification improves
correctness from 67\% to 91\% and from 82\% to 96\%,
respectively, with marginal gains from subsequent verification.
These results show that stronger verification benefits weaker
LLMs, while specification clarification drives most gains
for stronger LLMs, where formal proving primarily
provides certification.

\begin{table}[!t]
\centering
\caption{Refinement proof outcomes across cycle-level
($S_C$), transaction-level ($S_T$), and \lrtl ($R$) models.}
\vspace{-.05in}
\label{tbl:proof}
\scriptsize
\setlength{\tabcolsep}{5pt}
\renewcommand{\arraystretch}{1.1}

\resizebox{1\columnwidth}{!}{%
\begin{tabular}{lcccccc}
\toprule
\multirow{2}{*}{\textbf{Benchmark}} &
\multicolumn{2}{c}{$S_C \refines S_T$} &
\multicolumn{2}{c}{$R \refines S_C$} &
\multicolumn{2}{c}{$R \refines S_T$} \\
\cmidrule(lr){2-3}
\cmidrule(lr){4-5}
\cmidrule(lr){6-7}
& Full & Partial
& Full & Partial
& Full & Partial \\
\midrule
VerilogEval & 96.8\% & 3.2\%  & 95.5\% & 4.5\%  & 98.7\% & 1.3\% \\
RTLLM       & 84.0\% & 16.0\% & 80.0\% & 20.0\% & 90.0\% & 10.0\% \\
CVDP        & 83.3\% & 16.7\% & 57.7\% & 42.3\% & 84.6\% & 15.4\% \\
ChipBench   & 84.4\% & 15.6\% & 57.8\% & 42.2\% & 84.4\% & 15.6\% \\
\midrule
Overall     & \textbf{90.0\%} & 10.0\%
            & \textbf{79.0\%} & 21.0\%
            & \textbf{92.1\%} & 7.9\% \\
\bottomrule
\end{tabular}%
}
% \vspace{-0.1in}
\end{table}

% ============================================================

\subsection{Runtime and Cost}
\label{sec:runtime}
Stage~1 provides substantial correctness gains at low cost,
requiring approximately 1--3 minutes per design for specification
clarification and consistency checking.
Stage~2 incurs approximately 5--10$\times$ higher runtime and token cost
than direct RTL generation, mainly due to refinement relation
construction, invariant discovery, and theorem proving.
This overhead is expected to decrease with advances in LLM reasoning
and agentic theorem proving, as well as reusable proof
libraries~\cite{lyu2026rtl2lean,yang2026circuitprover}.
These advances could make machine-checked refinement
a routine part of AI-native hardware development.

\section{Discussion}
\label{sec:limits}

\textbf{Case studies.}
\Cref{fig:case1} illustrates the benefits of model-level,
unbounded refinement and the proof techniques used by \sys.
The left panels show how property-based and bounded checking
can miss functional errors, while the right panels demonstrate
compositional proof reuse and cross-abstraction reasoning.
To demonstrate applicability beyond existing simplified RTL generation benchmarks,
we further verify a five-stage RISC-V CPU supporting 38 instructions,
proving that its generated RTL refines an executable
ISA-level specification of the supported subset.
The full case study is available
at~\url{https://hkust-zhiyao.github.io/LeanHardware/#case-study}.

\textbf{Rethinking hardware specifications for AI-native design optimization and verification.}
Current RTL generation benchmarks often mix functional requirements
and cycle-level constraints in a single natural-language specification,
without clearly distinguishing required behavior from implementation choices.
We advocate a specification hierarchy separating
\emph{functional behavior}, \emph{cycle-level reference}, and
\emph{RTL implementation}.
The specification should define what must be preserved as
\emph{verification constraints}, while leaving implementation
choices that can vary as an \emph{optimization space}.
This separation would allow AI agents to explore alternative
microarchitectures and latency/throughput trade-offs,
with refinement proofs ensuring that required behavior is preserved.
Transaction-level refinement can further expand the design space
beyond existing RTL optimizations~\cite{zhang2026cedar,drrtl} constrained by cycle-accurate equivalence checking.\looseness=-1

\section{Conclusion}

We present \sys, a proof-native framework for reliable vibe hardware development
that connects specification clarification, RTL generation, and machine-checked
formal verification in a unified Lean~4 workflow.
Across 329 designs from four RTL generation benchmarks,
\sys achieves 98\%, 98\%, 94\%, and 91\% functional
correctness on VerilogEval, RTLLM, CVDP, and ChipBench,
respectively.
It establishes machine-checked RTL refinement proofs
against cycle-level and transaction-level specifications
for 79.0\% and 92.1\% of the designs, respectively.
Our results show that specification quality is a major remaining source of
failure for stronger RTL generators, while formal proving provides reliable
certification.

\section*{Content Generated by AI}
ChatGPT (OpenAI) was used for manuscript language polishing,
partial code implementation and debugging, and AI-assisted
theorem proving as part of our methodology.
All AI-assisted content and code were reviewed by the authors,
and generated proofs were independently checked by Lean 4.
The authors take responsibility for the final results.

% \section{Acknowledgement}
% This work is supported by Hong Kong Research Grants Council (RGC) CRF Grant C6003-24Y, National Natural Science Foundation of China (NSFC) 62304192, and ACCESS – AI Chip Center for Emerging Smart Systems, sponsored by InnoHK, Hong Kong SAR. 
% We thank HKUST Fok Ying Tung Research Institute and National Supercomputing Center in Guangzhou Nansha Sub-center for computational resources.

%The authors would like to thank HKUST Fok Ying Tung Research Institute and National Supercomputing Center in Guangzhou Nansha Sub-center for providing high-performance computational resources. 

% \clearpage

\balance
\bibliographystyle{IEEEtran}
\bibliography{ref}

@article{chang2023chipgpt,
  title={Chipgpt: How far are we from natural language hardware design},
  author={Chang, Kaiyan and Wang, Ying and Ren, Haimeng and Wang, Mengdi and Liang, Shengwen and Han, Yinhe and Li, Huawei and Li, Xiaowei},
  journal={arXiv preprint arXiv:2305.14019},
  year={2023}
}

@article{liu2024rtlcoder,
  title={RTLCoder: Fully Open-Source and Efficient LLM-Assisted RTL Code Generation Technique},
  author={Liu, Shang and Fang, Wenji and Lu, Yao and Wang, Jing and Zhang, Qijun and Zhang, Hongce and Xie, Zhiyao},
  journal={IEEE Transactions on Computer-Aided Design of Integrated Circuits and Systems (TCAD)},
  year={2024},
  publisher={IEEE}
}

@article{fang2025cfm,
  title={A Survey of Circuit Foundation Model: Foundation AI Models for VLSI Circuit Design and EDA},
  author={Fang, Wenji and Wang, Jing and Lu, Yao and Liu, Shang and Wu, Yuchao and Ma, Yuzhe and Xie, Zhiyao},
  journal={arXiv preprint arXiv:2504.03711 },
  year={2025}
}

@inproceedings{li2025specllm,
  title={Specllm: Exploring generation and review of vlsi design specification with large language model},
  author={Li, Mengming and Fang, Wenji and Zhang, Qijun and Xie, Zhiyao},
  booktitle={2025 International Symposium of Electronics Design Automation (ISEDA)},
  pages={749--755},
  year={2025},
  organization={IEEE}
}

@article{kong2026progressive,
  title={A Progressive Approach to Synthesizable RTL Design Generation Using LLMs},
  author={Kong, Xiangfei and Tabassum, Tasnim and Abdelwahab, Marwan and Zheng, Hao},
  journal={arXiv preprint arXiv:2607.18519},
  year={2026}
}

@inproceedings{chang2024data,
  title={Data is all you need: Finetuning llms for chip design via an automated design-data augmentation framework},
  author={Chang, Kaiyan and Wang, Kun and Yang, Nan and Wang, Ying and Jin, Dantong and Zhu, Wenlong and Chen, Zhirong and Li, Cangyuan and Yan, Hao and Zhou, Yunhao and others},
  booktitle={Design Automation Conference (DAC)},
  year={2024}
}

@article{zhao2025codev,
  title={Codev: Empowering llms with hdl generation through multi-level summarization},
  author={Zhao, Yang and Huang, Di and Li, Chongxiao and Jin, Pengwei and Song, Muxin and Xu, Yinan and Nan, Ziyuan and Gao, Mingju and Ma, Tianyun and Qi, Lei and others},
  journal={IEEE Transactions on Computer-Aided Design of Integrated Circuits and Systems (TCAD)},
  year={2025},
  publisher={IEEE}
}

@inproceedings{wang2025large,
  title={Large language model for verilog generation with code-structure-guided reinforcement learning},
  author={Wang, Ning and Yao, Bingkun and Zhou, Jie and Hu, Yuchen and Wang, Xi and Jiang, Zhe and Guan, Nan},
  booktitle={2025 IEEE International Conference on LLM-Aided Design (ICLAD)},
  pages={164--170},
  year={2025},
  organization={IEEE}
}

@article{yin2026cppl,
  title={CPPL: A Circuit Prompt Programming Language},
  author={Yin, Shuo and Wang, Yihe and Zou, Lancheng and Yao, Xufeng and Chen, Tinghuan and Bai, Chen and Wang, Zhengrong and Ho, Tsung-Yi and Yu, Bei},
  journal={arXiv preprint arXiv:2605.17892},
  year={2026}
}

@article{li2026formalrtl,
  title={FormalRTL: Verified RTL Synthesis at Scale},
  author={Li, Kezhi and Li, Min and Wen, Xiangyu and Zhao, Shibo and Wu, Jieying and Huang, Junhua and Xu, Qiang},
  journal={arXiv preprint arXiv:2603.08738},
  year={2026}
}

@article{tran2026open,
  title={Open-Source LLM-Driven Formal Verification: A Multi-Agent Pipeline for RTL Repair},
  author={Tran, Ha Trung},
  journal={arXiv preprint arXiv:2607.28877},
  year={2026}
}

@inproceedings{drrtl,
  title={{Dr. RTL}: Autonomous Agentic {RTL} Optimization through Tool-Grounded Self-Improvement},
  author={Fang, Wenji and Lu, Yao and Liu, Shang and Wang, Jing and Guo, Ziyan and He, Junxian and Tu, Fengbin and Xie, Zhiyao},
  booktitle={International Conference on Computer-Aided Design (ICCAD)},
  year={2026}
}

@article{zhang2026cedar,
  title={Cedar: Learning to Optimize RTL via Accumulating Verified Rewrite Rules},
  author={Zhang, Niansong and Deng, Chenhui and Kuehn, Johannes Maximilian and Ho, Chia-Tung and Yu, Cunxi and Zhang, Zhiru and Khailany, Brucek},
  year={2026}
}

@article{liu2026veri,
  title={Veri-Sure: A Contract-Aware Multi-Agent Framework with Temporal Tracing and Formal Verification for Correct RTL Code Generation},
  author={Liu, Jiale and Zhou, Taiyu and Jiang, Tianqi},
  journal={arXiv preprint arXiv:2601.19747},
  year={2026}
}

@article{cheng2026hint,
  title={HINT: Toward an Executable Hardware-Intent Representation Layer for LLM-Driven RTL Generation},
  author={Cheng, Tairan and Liu, Yi and Zuo, Dongsheng and Shi, Zhengyuan and Zhang, Hongji and Hu, Xiangfei and He, Maoshuo and Yan, Hao and Xu, Qiang},
  journal={arXiv preprint arXiv:2608.07625},
  year={2026}
}

@article{thakur2024verigen,
  title={Verigen: A large language model for verilog code generation},
  author={Thakur, Shailja and Ahmad, Baleegh and Pearce, Hammond and Tan, Benjamin and Dolan-Gavitt, Brendan and Karri, Ramesh and Garg, Siddharth},
  journal={ACM Transactions on Design Automation of Electronic Systems},
  volume={29},
  number={3},
  pages={1--31},
  year={2024},
  publisher={ACM New York, NY}
}

@article{pinckney2025revisiting,
  title={Revisiting verilogeval: A year of improvements in large-language models for hardware code generation},
  author={Pinckney, Nathaniel and Batten, Christopher and Liu, Mingjie and Ren, Haoxing and Khailany, Brucek},
  journal={ACM Transactions on Design Automation of Electronic Systems (TODAES)},
  volume={30},
  number={6},
  pages={1--20},
  year={2025},
  publisher={ACM New York, NY}
}

@article{xiong2026cktformalizer,
  title={CktFormalizer: Autoformalization of Natural Language into Circuit Representations},
  author={Xiong, Jing and Han, Qi and Ding, Chenchen and Xiao, He and Su, Zunhai and Tao, Chaofan and Wong, Ngai},
  journal={arXiv preprint arXiv:2605.07782},
  year={2026}
}

@article{yang2026circuitprover,
  title={CircuitProver: Agentic Lean 4 Theorem Proving with Reusable Circuit Proof Library for Hardware Verification},
  author={Yang, Ziyi and Fang, Wenji and Chen, Chen and Xie, Zhiyao and Zhang, Hongce},
  journal={arXiv preprint arXiv:2607.27259},
  year={2026}
}

@article{zang2025dawn,
  title={The dawn of agentic eda: A survey of autonomous digital chip design},
  author={Zang, Zelin and Song, Yuhang and Wang, Aili and Ling, Bingo Wing-Kuen and Sun, Qi and Lei, Zhen and Yang, Fuji and Zhuo, Cheng and Luo, Jiebo},
  journal={arXiv preprint arXiv:2512.23189},
  year={2025}
}

@inproceedings{ho2025verilogcoder,
  title={Verilogcoder: Autonomous verilog coding agents with graph-based planning and abstract syntax tree (ast)-based waveform tracing tool},
  author={Ho, Chia-Tung and Ren, Haoxing and Khailany, Brucek},
  booktitle={Proceedings of the AAAI Conference on Artificial Intelligence},
  volume={39},
  number={1},
  pages={300--307},
  year={2025}
}

@article{li2026interpretable,
  title={Interpretable and Verifiable Hardware Generation with LLM-Driven Stepwise Refinement},
  author={Li, You and Mandell, Samuel and Pan, David Z},
  journal={arXiv preprint arXiv:2606.19387},
  year={2026}
}

@article{lyu2026rtl2lean,
  title={Rtl2lean: Automated RTL-to-Lean Translation with Hierarchical Theorem Generation and Lemma Reuse},
  author={Lyu, Hongqin and Dong, Junxing and Wang, Yonghao and Chao, Zhiteng and Wang, Tiancheng and Li, Huawei},
  journal={arXiv preprint arXiv:2607.16855},
  year={2026}
}

@article{clarke2009model,
  title={Model checking: algorithmic verification and debugging},
  author={Clarke, Edmund M and Emerson, E Allen and Sifakis, Joseph},
  journal={Communications of the ACM},
  volume={52},
  number={11},
  pages={74--84},
  year={2009},
  publisher={ACM New York, NY, USA}
}

@inproceedings{mann2021pono,
  title={Pono: a flexible and extensible SMT-based model checker},
  author={Mann, Makai and Irfan, Ahmed and Lonsing, Florian and Yang, Yahan and Zhang, Hongce and Brown, Kristopher and Gupta, Aarti and Barrett, Clark},
  booktitle={International Conference on Computer Aided Verification (CAV)},
  pages={461--474},
  year={2021},
  organization={Springer}
}

@article{choi2017kami,
  title={Kami: a platform for high-level parametric hardware specification and its modular verification},
  author={Choi, Joonwon and Vijayaraghavan, Muralidaran and Sherman, Benjamin and Chlipala, Adam and Arvind},
  journal={Proceedings of the ACM on Programming Languages},
  volume={1},
  number={ICFP},
  pages={1--30},
  year={2017},
  publisher={ACM New York, NY, USA}
}

@incollection{gordon1988hol,
  title={HOL: A proof generating system for higher-order logic},
  author={Gordon, Michael JC},
  booktitle={VLSI specification, verification and synthesis},
  pages={73--128},
  year={1988},
  publisher={Springer}
}

@inproceedings{moura2021lean,
  title={The lean 4 theorem prover and programming language},
  author={Moura, Leonardo de and Ullrich, Sebastian},
  booktitle={International Conference on Automated Deduction},
  pages={625--635},
  year={2021},
  organization={Springer}
}

@inproceedings{yang2023leandojo,
  title={{LeanDojo}: Theorem Proving with Retrieval-Augmented Language Models},
  author={Yang, Kaiyu and Swope, Aidan M. and Gu, Alex and Chalamala, Rahul and Song, Peiyang and Yu, Shixing and Godil, Saad and Prenger, Ryan and Anandkumar, Anima},
  booktitle={Advances in Neural Information Processing Systems (NeurIPS)},
  year={2023}
}

@article{wu2022autoformalization,
  title={Autoformalization with large language models},
  author={Wu, Yuhuai and Jiang, Albert Qiaochu and Li, Wenda and Rabe, Markus and Staats, Charles and Jamnik, Mateja and Szegedy, Christian},
  journal={Advances in neural information processing systems (NeurIPS)},
  volume={35},
  pages={32353--32368},
  year={2022}
}

@article{pinckney2025comprehensive,
  title={Comprehensive verilog design problems: A next-generation benchmark dataset for evaluating large language models and agents on rtl design and verification},
  author={Pinckney, Nathaniel and Deng, Chenhui and Ho, Chia-Tung and Tsai, Yun-Da and Liu, Mingjie and Zhou, Wenfei and Khailany, Brucek and Ren, Haoxing},
  journal={arXiv preprint arXiv:2506.14074},
  year={2025}
}

@inproceedings{liu2024openllm,
  title={Openllm-rtl: Open dataset and benchmark for llm-aided design rtl generation},
  author={Liu, Shang and Lu, Yao and Fang, Wenji and Li, Mengming and Xie, Zhiyao},
  booktitle={International Conference on Computer-Aided Design (ICCAD)},
  year={2024}
}

@inproceedings{kumarappan2025leanagent,
  title={Leanagent: Lifelong learning for formal theorem proving},
  author={Kumarappan, Adarsh and Tiwari, Mohit and Song, Peiyang and George, Robert Joseph and Xiao, Chaowei and others},
  booktitle={International Conference on Learning Representations (ICLR)},
  year={2025}
}

@inproceedings{kundu2007automated,
  title={Automated refinement checking of concurrent systems},
  author={Kundu, Sudipta and Lerner, Sorin and Gupta, Rajesh},
  booktitle={2007 IEEE/ACM International Conference on Computer-Aided Design (ICCAD)},
  pages={318--325},
  year={2007},
  organization={IEEE}
}

@article{fang2023r,
  title={r-map: Relating implementation and specification in hardware refinement checking},
  author={Fang, Wenji and Hu, Guangyu and Zhang, Hongce},
  journal={IEEE Transactions on Computer-Aided Design of Integrated Circuits and Systems (TCAD)},
  volume={42},
  number={12},
  pages={5113--5126},
  year={2023},
  publisher={IEEE}
}

@article{huang2018instruction,
  title={Instruction-level abstraction (ila) a uniform specification for system-on-chip (soc) verification},
  author={Huang, Bo-Yuan and Zhang, Hongce and Subramanyan, Pramod and Vizel, Yakir and Gupta, Aarti and Malik, Sharad},
  journal={ACM Transactions on Design Automation of Electronic Systems (TODAES)},
  year={2018},
}

@article{muller2026llm,
  title={LLM-enabled Behavior Driven Development Workflow for Formally Verified Hardware Designs},
  author={M{\"u}ller, Luca and Liu, Qian and Drechsler, Rolf},
  journal={arXiv preprint arXiv:2609.15318},
  year={2026}
}

@article{bing2026speclens,
  title={SpecLens: LLM-Based Verilog Generation with Specification-Derived Constraints via Behavioral Divergence},
  author={Bing, Wen and Li, Bing},
  journal={arXiv preprint arXiv:2609.16729},
  year={2026}
}

@article{jha2025proof2silicon,
  title={Proof2Silicon: Prompt Repair for Verified Code and Hardware Generation via Reinforcement Learning},
  author={Jha, Manvi and Wan, Jiaxin and Chen, Deming},
  journal={arXiv preprint arXiv:2509.06239},
  year={2025}
}

@article{zhao2026vclare,
  title={VClare: Resolving Imperfect Specifications in LLM-Based Verilog Generation},
  author={Zhao, Zhuorui and Li, Bing and Li, Yu and Yan, Zheyu and Schlichtmann, Ulf},
  journal={arXiv preprint arXiv:2607.24854},
  year={2026}
}

@article{biere2007aiger,
  title={The AIGER and-inverter graph (AIG) format version 20071012},
  author={Biere, Armin},
  year={2007}
}

@article{yu2026chipbench,
  title={ChipBench: A next-step benchmark for evaluating LLM performance in AI-aided chip design},
  author={Yu, Zhongkai and Zhou, Chenyang and Lin, Yichen and Zhang, Hejia and Ye, Haotian and Cui, Junxia and Pan, Zaifeng and Zhao, Jishen and Ding, Yufei},
  journal={arXiv preprint arXiv:2601.21448},
  year={2026}
}

@article{wang2026correctrtl,
  title={CorrectRTL: Boost RTL Generation Quality Through Automated Self-Correction with Instruction Decomposition},
  author={Wang, Jing and Liu, Shang and Zhou, Hangan and Fang, Wenji and Wu, Yuchao and Zhu, Yugao and Xie, Zhiyao},
  journal={arXiv preprint arXiv:2610.24977},
  year={2026}
}

@article{yu2026agentic,
  title={Agentic Hardware Design as Repository-Level Code Evolution},
  author={Yu, Cunxi and Deng, Chenhui and Pinckney, Nathaniel and Khailany, Brucek},
  journal={arXiv preprint arXiv:2606.28279},
  year={2026}
}

\end{document}